# Reactive Accelerated Aging for *In Vitro* Hydrogel Degradation Studies

Alina Schadenhofer[1], Julia Körner[2]

[1]Leibniz University Hannover, Germany; [2]Leibniz Institute for Solid State and Materials Research Dresden, Germany

**Abstract**

Reactive accelerated aging (RAA) is a versatile *in vitro* method for evaluating long-term degradation of implantable materials, but its application to synthetic polymers remains largely unexplored. This study systematically investigated the aging conditions governing degradation of synthetic, biostable hydrogels. Polyacrylamide-based hydrogels were used as a model system because of their broad biomedical applications. Samples were exposed to different aging regimes, and material degradation was quantified by gravimetry, optical microscopy, and swelling experiments. The synergistic effects of elevated temperature and reactive oxygen species were identified, establishing RAA as a promising approach for evaluating synthetic polymer durability and post-polymerization network modification.

## 1. Introduction

Biomedical appliances require rigorous testing before being assessed in clinical trials. With some exceptions, the accepted standard for pre-clinical testing is the use of laboratory animals. Animal experiments, however, are time consuming, expensive, and require specialized facilities and trained personnel. Thus, many initiatives aim to reduce or replace animal experimentation as well as establish better conditions for laboratory animals. This 3R-concept (refine, reduce, replace) strongly supports the application of *in vitro* assays to preclinical testing regimes to reduce the number of animal-based trials [1]. To show aspects of substance safety for subsequent use in patients, several assays have been standardized and approved [2]. These can be divided into cell-based approaches and fully artificial methods where chemical reactions are employed to mimic *in vivo* processes [3,4]. Challenges of cell-based methods include that outcomes strongly depend on the cells used, the type of assay and that they can usually only offer insights into specific issues (e.g. cytotoxicity, skin sensitization) [5]. Approaches based on physico-chemical conditions aim at targeting material degradation from a broader perspective by replicating inflammatory conditions *in vitro* but cannot cover the full spectrum of a biological response [6].

One method from the latter category is reactive accelerated aging (RAA), which enables comparative studies on degradation of biomedical implants in *in vitro* conditions. By exposing materials to temperatures and concentrations of reactive oxygen species (ROS) significantly higher than *in vivo*, conditions similar to what would occur during an immune response in a living organism are mimicked, but at a (much) faster rate [6]. Many applications of this method so far target the aging of neural implants and coating materials for implantable devices, such as polyether, polyethylene, PDMS-based polyurethanes, parylene-C and polyimide [7-15]. While degradation patterns and failure modes obtained through RAA are similar to those observed *in vivo*, suitable aging conditions and acceleration factors are not generalizable and have to be determined for each new material class separately.

In the presented study, we report on the investigation of reactive accelerated aging conditions for polyacrylamide (PAM)-based hydrogels. These are synthetic polymer networks that can retain large quantities of liquid, resulting in mechanical properties similar to tissue and an easily achievable biocompatibility. Furthermore, they are non-toxic, bio-stable (i.e., only slowly degrade under *in vivo* conditions), and highly versatile in their mechanical and chemical compositions and properties [16]. Besides providing a polymer scaffold and support matrix for biomedical applications such as coatings, drug delivery and tissue engineering, PAM hydrogels also offer the potential for incorporating stimulus responsiveness [17-19]. In this case, modifications of the polymer network can enable a repeatable and reversible volume-phase transition in response to a wide variety of physical and chemical stimuli. For example, integration of phenyl-boronic acid into the PAM network results in a substantial swelling/deswelling response in the presence of salt ions and glucose [20,21].

Due to this broad ability for material engineering and tailoring, as well as many different use cases, PAM hydrogel was selected as the model candidate for investigating RAA conditions in synthetic, biocompatible and non-degradable hydrogels.

Generally, samples undergoing RAA are immersed in a saline buffer solution at an elevated temperature of (60 – 80) °C. In most cases, added hydrogen peroxide ($H_2O_2$) assumes the role of reactive oxygen species that mimic oxidative *in vivo* processes [11,12,22]. While these conditions are well established and experimentally corroborated for studies of neural probes, it is currently an open question if they can be transferred to aging studies of synthetic polymer materials. In particular, it is unknown if RAA of polymers does require both conditions, i.e., elevated temperature and hydrogen peroxide, or if either one suffices to instigate material degradation. Therefore, a systematic study of reactive accelerated aging conditions with the synthetic model polymer polyacrylamide was conducted to deduce the relevant base conditions for polymer aging. Three types of aging experiments were performed: (i) combined increased temperature and presence of hydrogen peroxide, (ii) increased temperature only, and (iii) hydrogen peroxide only at room temperature. Polymer degradation was assessed through gravimetry before and after aging, determination of swelling response (weight change) to cycling between two solutions with different ionic strengths after aging, and optical microscopy analysis. The results presented in the following demonstrate that a significant polymer break-down can be achieved solely through an increased temperature, but that the combination of temperature and hydrogen peroxide results in a much stronger and faster degradation. Conversely, hydrogen peroxide by itself is not sufficient to induce any observable polymer changes.

## 2. Materials and Methods

### 2.1 Chemicals

40% Acrylamide solution (monomers), Lithium-Phenyl-2,4,6-trimethylbenzoylphosphinate (LAP, photoinitiator), N,N′-Methylenebis-(acrylamide) (BIS, crosslinker), and 35% hydrogen peroxide solution (for aging experiments) were obtained from Sigma Aldrich Chemie GmbH, Germany. Tablets for preparation of phosphate-buffered saline (PBS) solution (Roti®Fair PBS 7.4) were purchased from Carl Roth GmbH & Co. KG, Germany. All chemicals were used as received.

1x PBS solution was prepared by dissolving one PBS tablet in 500 ml deionized water and 0.25x PBS solution was obtained by mixing 1 part of 1x PBS solution with 3 parts of deionized water.

### 2.2 Hydrogel synthesis and sample preparation

Polyacrylamide (PAM) hydrogels were synthesized from a precursor solution. For 1 ml of precursor, 284 µl of acrylamide solution were mixed with 3.7 mg BIS and 4.7 mg LAP in 716 µl deionized water and subsequently degassed with nitrogen.

The precursor solution was pipetted into a mold consisting of two standard glass slides separated by a polylactic acid (PLA) mold of 1 mm thickness and 2 cm diameter until the mold was completely filled, and polymerized by UV photopolymerization at 405 nm with a UV lamp at a defined distance of 5 cm for 1 minute.

The resulting 1 mm thick circular hydrogel discs of 2 cm diameter were removed from the mold and washed at room temperature in deionized water for four days with daily liquid exchange to remove all unreacted components.

Afterwards, the discs were immersed in 1x phosphate-buffered saline (PBS) solution for 24 h at room temperature to allow for full equilibrium of the polymer. The storage in PBS was necessary as this is the base for the subsequent aging experiments.

Prior to the aging experiments, smaller discs of 5 mm diameter were punched out from the larger ones with a biopsy tool. This was done to allow for a statistical analysis accounting for sample-to-sample and batch variations.

## 2.3 Reactive accelerated aging setup

The basic closed-loop reactive accelerated aging principle is depicted in **fig. 1a**. It consists of a reaction container on a hot plate that holds the samples and is connected to a pump system. Furthermore, sensors in the reaction container monitor relevant setup parameters such as temperature, pH and the concentration of used chemicals. A microcontroller processes the sensor signals and controls the pumps if adjustments of the aging solution are necessary. In general, this can be fully automated to run independently over extended periods of time [22]. Usually, a base solution of PBS with added hydrogen peroxide ($H_2O_2$) as reactive oxygen species is employed to mimic *in vivo* degradation processes. The temperature range is set between (60 – 80) °C to achieve the accelerated aging.

In the presented study, the aging setup depicted in **fig. 1b** was used. As reaction vessel, a commercially available borosilicate glass bowl with a sealing plastic cover was modified to fit setup components. The sample holder plate was a custom-designed 3D-printed polycarbonate structure with designated spots for sensors and individual sample holders for hydrogels (see details in **fig. 1c**). The holders were modified cell strainers (*pluriStrainer 500µm*, *Pluriselect, Germany*) that ensure stable storage of the samples during the aging experiment and easy handling when groups of samples were removed from the setup.

The reaction buffer was made of 1xPBS solution with 20 mmol/l hydrogen peroxide ($H_2O_2$) as reactive oxygen species. A hot plate (*RCT standard, IKA, Germany*) with magnetic stirring was employed to heat the solution to 67 °C and maintain a constant temperature through monitoring with the plates’ internal temperature sensor. Continuous stirring with a magnetic stir bar and automated addition of 10 ml of fresh reaction buffer (1xPBS/20 mM $H_2O_2$) every 5 hours with a syringe pump (*KD Scientific Legato 110, WPI, Germany*) ensured consistent conditions in the reaction vessel throughout the experiment.

For continuous monitoring of the aging conditions, commercially available sensors were integrated in the setup. The pH-probe (*pH3000 Research Grade, Atlas Scientific, USA*) and temperature sensor (*DS18B20, Analog Devices, USA*) were connected to a Raspberry Pi 4 (*Raspberry Pi® 4 B Essentials Kit (8 GB RAM), Conrad Electronics, Germany*) and a self-written Python code enabled automated setup control and parameter logging at defined time intervals.

$H_2O_2$ concentrations were tested manually every 24 h using Supelco MQuant® peroxide tests (*Sigma Aldrich, Germany*). Please note that the setup used in the presented study did not employ a second heated mixing beaker as indicated in the general setup sketch in **fig. 1a** for adjusting the hydrogen peroxide concentration. Instead, it was directly added into the reaction beaker as described above.

**Fig. 1d** summarizes the target aging conditions in the presented study and the respective monitoring method.

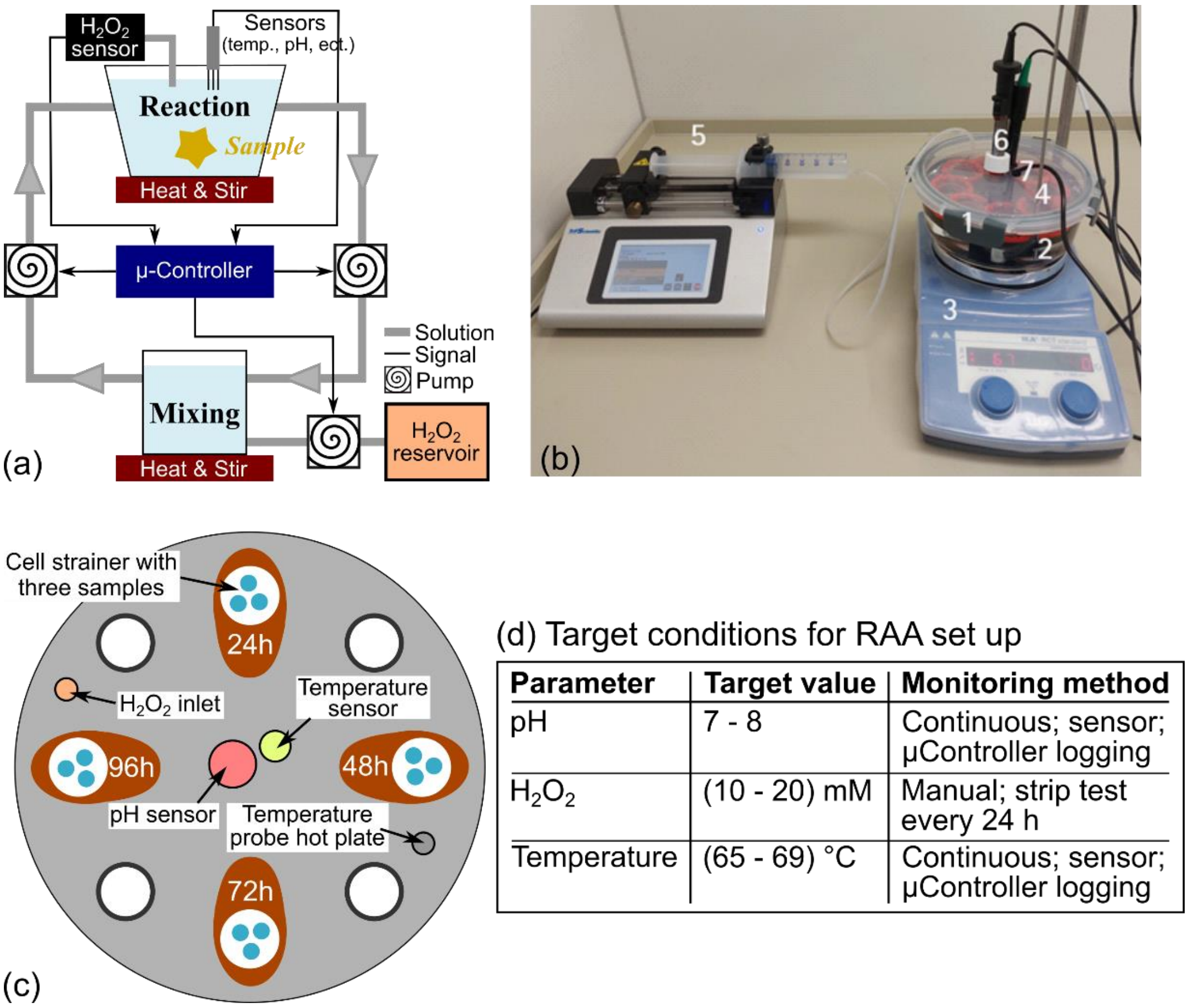

(d) Target conditions for RAA set up

| Parameter | Target value | Monitoring method |
| --- | --- | --- |
| pH | 7 - 8 | Continuous; sensor; µController logging |
| $H_2O_2$ | (10 - 20) mM | Manual; strip test every 24 h |
| Temperature | (65 - 69) °C | Continuous; sensor; µController logging |

**Fig. 1**: (a) Overview of basic closed-loop reactive accelerated aging (RAA) setup. (b) RAA setup used in the presented experiments: (1) reaction glass beaker, (2) custom-designed 3D printed polycarbonate sample holder (see details in subfigure (c)), (3) hot plate with magnetic stirrer, (4) hot plate temperature sensor, (5) programmable syringe pump for automated addition of aging solution, (6) pH-sensor, (7) temperature sensor. (c) Detailed view of the 3D printed sample holder with cell strainers containing the hydrogel sample groups for different aging times. Please note that for the presented study, only four of the available eight cell strainer slots have been used. (d) Target conditions and respective monitoring method for the presented RAA experiments.

## 2.4 Aging and characterization protocol

For aging experiments, the 5 mm diameter hydrogel discs were divided into five groups of three samples each. Before being introduced into the aging setup, every sample was weighed with a precision scale (*Pioneer PX225D, Ohaus, Germany*) to obtain the base weights. Thereby, hydrogels were freshly taken out of the 1x PBS storage solution, dabbed with a Kimtech PURE W4 wipe to remove excess fluid and weighed in a 35 mm x 10 mm petri dish containing 1x PBS. Initial sizes were determined by imaging hydrogels on top of a calibration ruler with a microscope camera *(reflecta DigiMicroscope USB 200, Reflecta, Germany)*, which was fixed at a defined distance from the calibration ruler. Additionally, microscopic images were taken with an optical microscope (*Zeiss Primotech, Zeiss, Germany*) at 5x magnification. To minimize sample damage through handling, the hydrogels were moved with a spatula at all times.

After initial characterization, one group of hydrogels denoted as “0 h” was directly stored in 1x PBS solution as baseline. All remaining hydrogels were transferred into their respective cell strainer in the RAA setup. Every 24 h, one group of hydrogels was removed from the setup, weighed and imaged as described above, and subsequently stored in 1x PBS solution. Hydrogel aging experiments were carried out for a total of 96 h.

To account for influences of increased temperature on the hydrogels right after removal from the setup, weighing was repeated at 7 days after the end of the aging experiment to ensure only permanent changes were considered during the subsequent analysis.

Aging experiments were performed for three different sets of conditions: (i) 67 °C temperature + 20 mM hydrogen peroxide in 1x PBS buffer, (ii) 67 °C + 1x PBS buffer only, and (iii) room temperature + 20 mM hydrogen peroxide in 1x PBS buffer.

For each case, 15 samples divided into five groups of three for aging times of [0; 24; 48; 72; 96] h were employed. All experiments were conducted two times. Hence, the overall results contain data points from a total of 90 hydrogel samples.

### 2.5 Swelling response determination

In addition to monitoring sample weights before and after aging as a static quantity, the weight change in response to cycling of the hydrogels between two different PBS concentrations (1x and 0.25 x) was evaluated as a dynamic response.

Please note that the hydrogel recipe used for this study (refer to section 2.2) results in an uncharged polymer. Thus, the expected response of an unaged sample to changes in ionic strength in the surrounding solution is small and only driven by diffusion gradients and respective equilibration leading to a minimal swelling/shrinking and, hence, weight change.

To determine whether aging influenced the reversible ionic strength response of the hydrogels, they were stored in fresh 1x PBS for 72 h to ensure full equilibrium. Then they were weighed immediately upon removal from 1x PBS and moved to 0.25x PBS. After 24 h, the hydrogels were weighed again and returned to 1x PBS. This sequence of steps was repeated two times for each hydrogel sample, with the last 0.25x PBS storage time being 72h to ensure maximal swelling. Fresh PBS solution was used for every exchange.

## 3. Results and discussion

### 3.1 Static weight change

The resulting static weight changes of hydrogels for all three aging conditions are depicted in **Fig. 2**. The plots show mean values and standard deviations for six samples per category (three samples per aging time and two runs of aging experiments).

Since it was not possible to distinguish the three samples per cell strainer, weight changes were obtained as relative values with respect to the averaged initial unaged weight as follows: the three samples in one cell strainer were initially weighed individually and the average value $\overline{w}_0$ calculated. After aging, they were again weighed individually and the results used to calculate the average $\overline{w}_a$. Hence, the relative weight change $\Delta\overline{w}$ in % is:

$$\Delta\overline{w} = \frac{\overline{w}_a - \overline{w}_0}{\overline{w}_0} \cdot 100\ \% \tag{1}$$

A positive value denotes swelling and a negative one shrinking, i.e., a weight loss due to release of liquid. A positive weight change is associated with an enhanced capability for uptake of liquid and therefore indicative of defects in the polymer. Fewer crosslinks lead to larger stretching of the remaining polymer network and a higher degree of water retention.

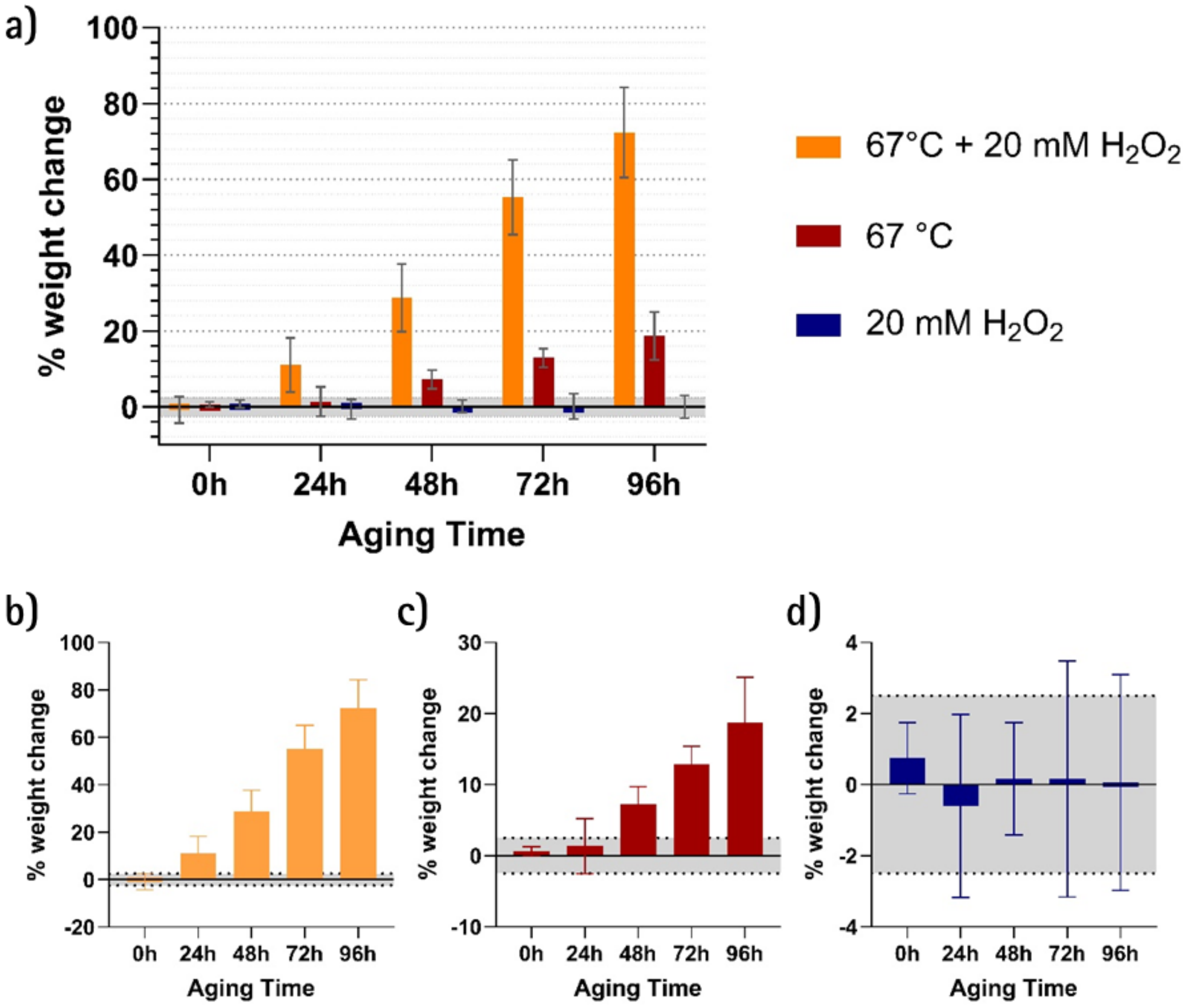

**Fig. 2:** Weight changes for PAM hydrogels for different aging times and conditions (note that 1x PBS is used as buffer in all experiments): (a) overview, (b) hydrogels aged with increased temperature and added hydrogen peroxide ($H_2O_2$), (c) hydrogels aged with elevated temperature only, d) hydrogels aged with $H_2O_2$ only and at room temperature. The grey area indicated the systematic weighing uncertainty of the scale and setup. All values are averages of six samples and relative weight changes were calculated based on **eq. (1)**.

It is evident that aging with hydrogen peroxide only (**Fig. 2d**) does not result in any statistically significant increase of weight. Conversely, aging at a temperature of 67 °C with and without additional $H_2O_2$ (**fig. 2b, c**) shows an almost linearly increasing weight change with time. While moderate changes of up to 20 % (after 96 h) are observed for elevated temperature only, the most significant effect is achieved by the combination of temperature and $H_2O_2$, resulting in weight gains of up to 75 % (after 96 h). Furthermore, aging with the full protocol indicates a substantial acceleration compared to the solely temperature-based counterpart: after 48 h in the elevated temperature plus $H_2O_2$ case, the weight change already surpasses the one that is achieved after 96 hours at elevated temperature only.

Temperature-dependent hydrolysis of PAM hydrogel and BIS crosslinker chains has been described previously to result in increased water contents in hydrogels, which were exposed to high temperatures [23]. PAM hydrolysis at high temperatures might be accelerated by the hydrogen peroxide present in the aging solution, which has been found to influence polymer- and crosslinker densities as well [24,25]. The synergistic combination of these effects is a likely explanation for the increase of sample weight in the presented aging experiments.

## 3.2 Optical microscopy analysis

The gravimetric results are corroborated by optical analysis as shown in **fig. 3** for a representative set of samples. Hydrogels aged with the full protocol (top row) exhibit a notable increase in diameter from 5 mm to almost 7 mm. Conversely, hydrogels aged with $H_2O_2$ only (bottom row) do not show a visible difference. The influence of temperature on hydrogel diameter is small but visible (middle row).

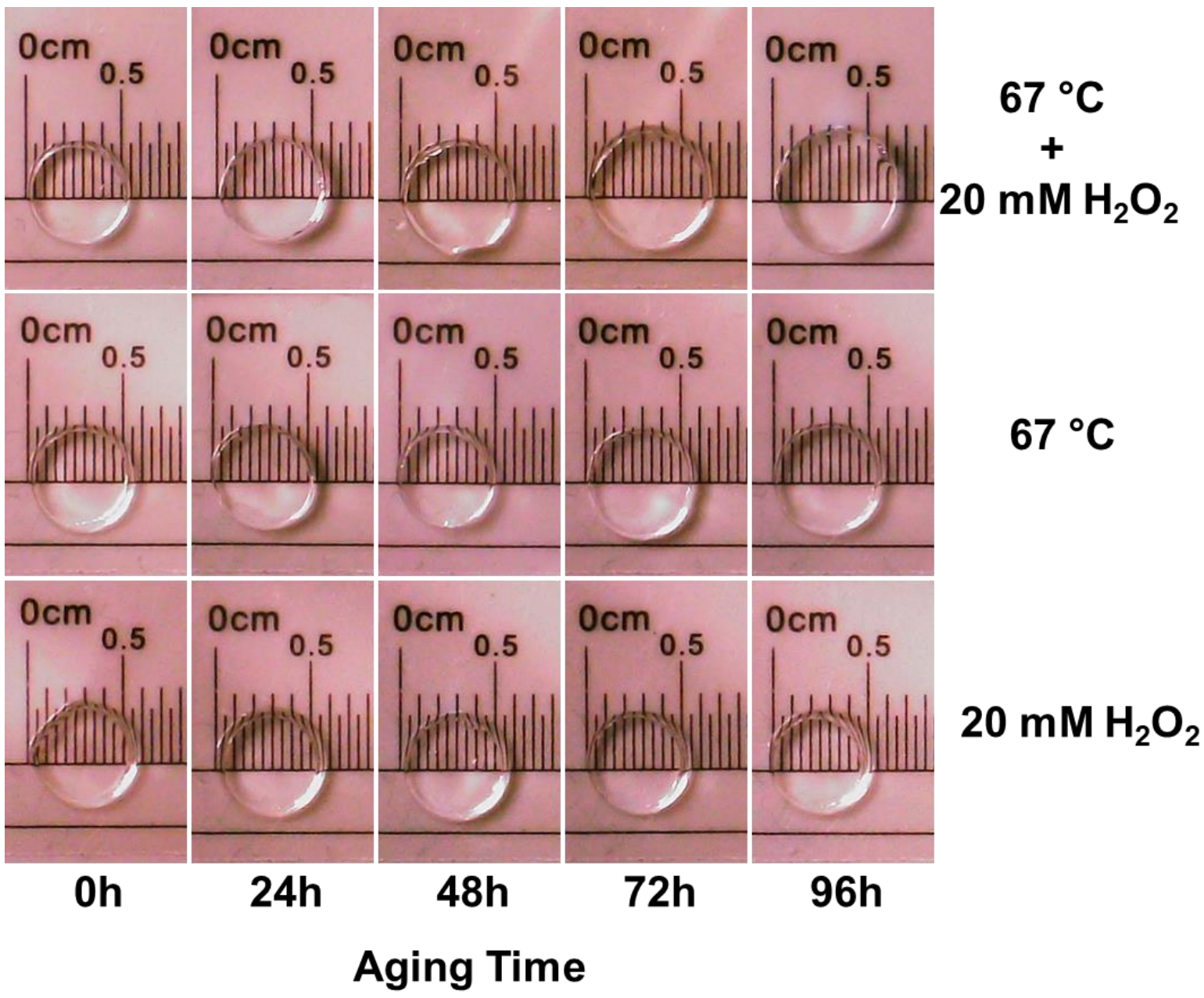

**Fig. 3**: Optical images obtained with a microscope camera of representative hydrogel samples for the respective aging times and conditions.

In addition to the overview images (**fig. 3**) obtained with the microscope camera, a more detailed evaluation with the light microscope (refer to section 2.4) did not reveal morphological changes which could be attributed to aging. Due to mechanical stress on the hydrogels during the imaging, weighing and aging processes, cracks and abrasions were visible on several samples, however, no significant correlation to aging time or recurring damage patters were found.

## 3.3 Reversible volume change in alternating ionic strength

**Fig. 4** depicts the average relative weight changes for all aging times and conditions when the samples were subjected to repeated cycling between 1x and 0.25x PBS solution with 24 h immersion time. The results support the conclusion from the static weight change data: samples aged with the full protocol, i.e., elevated temperature and hydrogen peroxide, exhibit the strongest weight changes and a linear dependence thereof on aging time.

For elevated temperature only, the linear time-dependence remains but the weight change is less pronounced. There is no observable increased weight change for hydrogels aged with $H_2O_2$ only. It appears as if there is a consistency in weight decrease in 0.25x PBS but this cannot be stated with certainty as the change of $\leq 3\%$ is within the uncertainty of the gravimetry measurement.

However, the cycling experiment also reveals that the swelling response is reversible and repeatable even after aging. In 0.25x PBS, the hydrogel samples consistently swell by the same degree and return to their initial weight when moved back into 1x PBS. This indicates that, despite the breaking of crosslinks, the hydrogel behavior remains stable for a specific aging time, at least for the limited number of cycles tested in this study.

Unaged samples (0 h) show the expected diffusion gradient- and ionic equilibrium-based small weight change characteristic of an uncharged PAM polymer in an ionic solution.

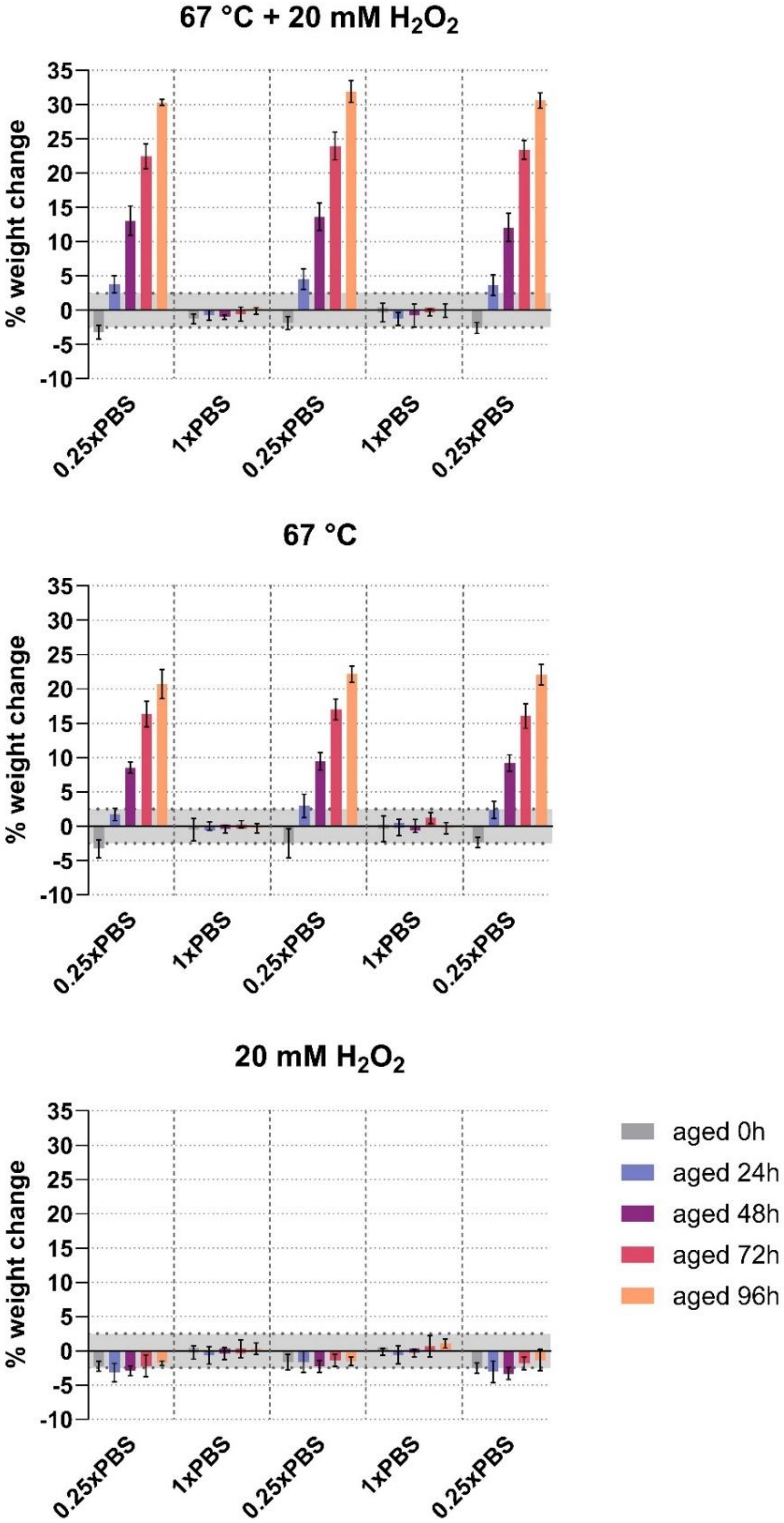

**Fig. 4:** Reversible swelling behavior of PAM hydrogels in response to cycling between two different ion-concentrations (1x PBS and 0.25x PBS solution) for all aging times and conditions. Sample weights were obtained after 24 h of immersion in the respective solution and weight changes of averaged values calculated based on **eq. (1)**. The grey area indicated the systematic weighing uncertainty of the scale and setup.

## 4. Summary

The presented investigation aimed at determining the base conditions for transferring the method of reactive accelerated aging to degradation of synthetic polymer materials. Therefore, the effect of different aging conditions, i.e., the influence of hydrogen peroxide, elevated temperature and a combination thereof, was systematically studied for the exemplary polyacrylamide-based hydrogel class. Static gravimetry, optical evaluation and the analysis of the swelling behavior in response to cycling in different ionic strength solutions provide a clear indication that polymer degradation can be initiated solely with increased temperature but not by only using hydrogen peroxide as reactive oxygen species. The most significant aging effects occur when elevated temperature and the presence of hydrogen peroxide are combined. In that case, a linear dependence of aging time on polymer chain break down (indicated by increased weight changes) is evident. Furthermore, with the full protocol, polymer degradation is substantially accelerated compared to temperature only.

Furthermore, the state of polymer break-down appears to be stable once the sample is removed from the aging setup. This opens an interesting perspective for future directions: besides employing RAA to study polymer degradation at an accelerated rate, it can also be used as a method to tailor polymers to a defined cross-linking density after initial polymerization. However, for this purpose future systematic studies that explicitly target the monitoring and evaluation of cross-linking density and microstructural changes in the polymer network are necessary.

To establish RAA as a reliable *in vitro* technique for polymer materials, further investigations targeting the determination of the acceleration factor and comparison of degradation patterns and failure modes with *in vivo* data are necessary. This will also indicate if enhanced aging protocols such as varying pH regimes or temperature patterns are necessary to account for acute and chronic immune responses more accurately.

The presented study provides the initial step for these directions by establishing the influences of the basic accelerated aging conditions.

## Acknowledgement

The authors would like to thank Sebastian Bihler and Ioannis Lampouras for supporting set up functionality and part of the experimental work.

## Conflict of interest

The authors declare no conflict of interest.

## Data availability statement

The data that support the findings of this study are available from the authors upon reasonable request.

## Funding

Not applicable as no external funding was received to conduct the presented research.

## Author Contributions

**A. S.**: methodology, validation, investigation, formal analysis, data curation, writing – original draft, visualization; **J. K.**: conceptualization, resources, writing – review & editing, supervision, project administration, funding acquisition.

# References

[1] D. K. Myers, *From in vivo to in vitro: The medical device testing paradigm shift*, ALTEX – Alternatives to Animal Experimentation, 34:479, 2017; doi: 10.14573/ALTEX.1608081

[2] U. Marx et al., *Biology-Inspired Microphysiological Systems to Advance Patient Benefit and Animal Welfare in Drug Development*, ALTEX – Alternatives to Animal Experimentation, 37(3):365, 2020; doi: 10.14573/altex.2001241

[3] OECD (2025), *Test No. 439: In Vitro Skin Irritation: Reconstructed Human Epidermis Test Method*, OECD Guidelines for the Testing of Chemicals, Section 4, OECD Publishing, Paris; doi:10.1787/9789264242845-en.

[4] OECD (2026), *Test No. 442E: In Vitro Skin Sensitisation: In Vitro Skin Sensitisation assays addressing the Key Event on activation of dendritic cells on the Adverse Outcome Pathway for Skin Sensitisation*, OECD Guidelines for the Testing of Chemicals, Section 4, OECD Publishing, Paris; doi:10.1787/9789264264359-en

[5] T. Hartung, *Toxicology for the twenty-first century*, Nature, 460: 208, 2009; doi:10.1038/460208a

[6] P. Takmakov et al., *Rapid evaluation of the durability of cortical neural implants using accelerated aging with reactive oxygen species,* Journal of Neural Engineering, 12(2):026003, 2015; doi:10.1088/1741-2560/12/2/026003

[7] Q. Zhao et al., *Glass wool-H2O2/CoCl2 test system for in vitro evaluation of biodegradative stress cracking in polyurethane* elastomers, Journal of Biomedical Materials Research, 29(4)467, 1995; doi: 10.1002/jbm.820290406

[8] D. Dempsey et al., *Comparative analysis of in vitro oxidative degradation of poly(carbonate urethanes) for biostability screening*, Journal of Biomedical Materials Research – Part A, 102(10):3649, 2014; doi:10.1002/jbm.a.35037

[9] G. Gallagher et al., *Environmental stress cracking performance of polyether and PDMS-based polyurethanes in an in vitro oxidation model*, Journal of Biomedical Materials Research – Part B Applied Biomaterials, 105(6):1544, 2017; doi:10.1002/jbm.b.33691

[10] T. Jain et al., *Accelerated In Vitro Oxidative Degradation Testing of Ultra-High Molecular Weight Polyethylene (UHMWPE)*, Journal of Biomedical Materials Research – Part B Applied Biomaterials, 112(11):e35495, 2024; doi:10.1002/jbm.b.35495

[11] M. Street et al., *Automated Reactive Accelerated Aging for Rapid In Vitro Evaluation of Neural Implants Performance*, Review of Scientific Instruments, 89(9):094301, 2018; doi:10.1063/1.5024686

[12] R. Caldwell et al., *Characterization of Parylene-C degradation mechanisms: In vitro reactive accelerated aging model compared to multiyear in vivo implantation*, Biomaterials, 232:119731, 2020, doi:10.1016/j.biomaterials.2019.119731

[13] C. Kuliasha et al., *In vitro Reactive-Accelerated-Aging (RAA) Assessment of Tissue Engineered Electronic Nerve Interfaces (TEENI)*, 40th Annual International Conference of the IEEE Engineering in Medicine and Biology Society (EMBC), 2018; doi:10.1109/EMBC.2018.8513458

[14] C. Kuliasha et al., *In Vitro Reactive-Accelerated-Aging Assessment of Anisotropic Conductive Adhesive and Back-End Packaging for Electronic Neural Interfaces*, 41st Annual International Conference of the IEEE Engineering in Medicine and Biology Society (EMBC), 2019; doi:10.1109/EMBC.2019.8856692

[15] L. Jiracek-Sapieha et al., *Reactive-Accelerated-Aging Testing of Thinned Tissue-Engineered Electronic Nerve Interfaces,* 45th Annual International Conference of the IEEE Engineering in Medicine & Biology Society (EMBC), 2023; doi:10.1109/EMBC40787.2023.10340337

[16] M. Bahram et al., *An Introduction to Hydrogels and Some Recent Applications*, In: S. B. Majee (Ed.), *Emerging Concepts in Analysis and Applications of Hydrogels*, 2016, Intech Open, London; doi:10.5772/64301

[17] Y. Qiu, et al., *Environment-sensitive hydrogels for drug delivery*, Advanced Drug Delivery Reviews, 53(3):321, 2001;doi:10.1016/S0169-409X(01)00203-4.

[18] R. Bhadani et al., *Studies on Water Swelling Behaviour of Polyacrylamide Hydrogels*, Macromolecular Symposia, 369(1):30, 2016; doi:10.1002/MASY.201600051.

[19] V. Penkavova et al., *Polyacrylamide hydrogels prepared by varying water content during polymerization: Material characterization, reswelling ability, and aging resistance*, Polymer Engineering and Science, 62(3):901, 2022; doi:10.1002/PEN.25895.

[20] T. Nguyen et al., *Manipulation of the Isoelectric Point of Polyampholytic Smart Hydrogels in Order to Increase the Range and Selectivity of Continuous Glucose Sensors*, Sensors and Actuators B: Chemical, 255(Part 1):1057, 2018; doi:10.1016/j.snb.2017.08.022

[21] G. Lin et al., *Osmotic Swelling Pressure Response of Smart Hydrogels Suitable for Chronically-Implantable Glucose Sensors*, Sensors and Actuators B: Chemical, 144(1);332, 2010; doi:10.1016/j.snb.2009.07.054

[22] K. Shen et al., *An Automated System for Reactive Accelerated Aging of Implant Materials with In-Situ Testing*, 42nd Annual International Conference of the IEEE Engineering in Medicine & Biology Society (EMBC), 2020; doi:10.1109/EMBC44109.2020.9176443

[23] C. Xiong et al., *Mechanism of Polyacrylamide Hydrogel Instability on High-Temperature Conditions*, ACS Omega, 3(9):10716, 2018; doi:10.1021/acsomega.8b01205.

[24] Q. Ma et al., *Theoretical studies of hydrolysis and stability of polyacrylamide polymers*, Polymer Degradation and Stability, 121:69, 2015; doi:10.1016/J.POLYMDEGRADSTAB.2015.08.012.

[25] J. Gao et al., *Accelerated chemical degradation of polyacrylamide*, Macromolecular Symposia, 144(1):179, 1999; doi:10.1002/MASY.19991440116